\documentclass[a4paper,10pt,twocolumn]{article}

\usepackage[T1]{fontenc}
\usepackage{amsmath,amssymb}
\usepackage{graphicx}
\usepackage{booktabs}
\usepackage{xcolor}
\usepackage{url}
\usepackage{indentfirst}
\usepackage{pdflscape}
\usepackage{stfloats}
\usepackage{caption}
\usepackage{rotating}
\usepackage{adjustbox}
\usepackage{float}
\usepackage{array}
\usepackage{tabularx}
\usepackage{doi}
\usepackage{authblk}
\usepackage{abstract}
\begin{document}

	\title{Constraining gravitational dipole radiation and the time variation of $G$ using multiple binary pulsars}
	
	\author[1]{Yuhan Dong}
	\author[1]{Xiaobin Cui}
	\author[1,2,3,4]{Xing Zhang\thanks{
			Corresponding author: zhxing@nwu.edu.cn}}

	\affil[1]{School of Physics, Northwest University,
		Xi'an 710127, China}
	\affil[2]{Shaanxi Key Laboratory for Theoretical Physics Frontiers,
		Xi'an 710127, China}
	\affil[3]{Peng Huanwu Center for Fundamental Theory,
		Xi'an 710127, China}
	\affil[4]{Fundamental Discipline Research Center for Quantum Science
		and Technology of Shaanxi Province, Xi'an 710127, China}

\twocolumn[

\maketitle
\begin{onecolabstract}
Gravitational dipole radiation and the time variation of the gravitational constant are among the most important predictions of many modified theories of gravity.
In this paper, we systematically constrain the model-independent parameterizations of these two effects using observational data from 25 binary pulsar systems.
In our parameterized model, we account for the effects of both the mass of the radiative scalar mode and the orbital eccentricity of the binary system on dipole radiation.
We find that the double pulsar PSR~J0737$-$3039 provides the most stringent constraint on the dipole radiation parameter, namely $\lvert B\rvert<3.8\times10^{-9}$ at the $95.4\%$ confidence level (CL).
A joint analysis of the binary pulsar systems PSR~J1713$+$0747 and PSR~J1946$+$2052 yields the tightest joint constraints on the dipole radiation and the time variation of the gravitational constant, giving $B=(0.4\pm4.6)\times10^{-9}$ and $\dot{G}/G=(-1.1\pm5.1)\times10^{-13}\,\mathrm{yr}^{-1}$ at the $68.3\%$ CL.
The results from all 25 binary pulsar systems exclude significant dipole radiation mediated by a massless scalar mode.
In addition, under the assumption that the radiation channel mediated by a massive scalar mode is kinematically closed by the mass threshold in all 25 binary pulsar systems, we obtain a lower bound on the scalar mode mass of $m_s\gtrsim6.1\times10^{-19}\,\mathrm{eV}$ at the $95.4\%$ CL.
The results of all tests reveal no significant deviations in the strong-field regime and are in good agreement with general relativity.
\end{onecolabstract}

\vspace{1em}
]

\saythanks

	\section{Introduction}
	\label{sec:introduction}
	General relativity (GR) remains the most successful theory of gravity, providing an excellent description of gravitational phenomena across a wide range of scales~\cite{Zhang:2017srh}.
	Nevertheless, it suffers from the quantization~\cite{Abbott:2017} as well as dark matter and dark energy problems~\cite{Guth:1981}.
	Testing GR is therefore a central task in modern physics, helping to establish its domain of validity and guide the search for a more complete theory of gravity.
	
	Binary pulsar systems~\cite{Damour:1992,Blanchard:2025} consist of a pulsar and a gravitationally bound companion, typically a compact object such as a white dwarf or another neutron star.
	Millisecond pulsars (MSPs), frequently found in such systems, have short and highly stable spin periods, making them precise astrophysical clocks~\cite{Zhu:2019}.
	This rotational stability enables long-term monitoring of pulse arrival times to yield precise measurements of post-Keplerian (PK) parameters. 
	Among the PK parameters, the orbital period derivative $\dot{P}_b$ can differ from the GR prediction in alternative theories and therefore plays an important role in testing GR~\cite{Damour:1992}.
	
	One possible source of such differences is dipole radiation, which is predicted by many modified gravity theories~\cite{Barausse:2016,Yagi:2014pulsar,Damour:1992tms}. 
	In such theories, additional propagating gravitational degrees of freedom, such as scalar mode, can introduce a dipole radiation channel absent in GR, carrying away orbital energy and modifying the orbital period derivative $\dot{P}_b$. 
	The potential importance of this additional channel is reflected in the lower post-Newtonian (PN) order of dipole radiation reaction. 
	Specifically, quadrupolar radiation reaction in GR enters at $2.5 \mathrm{PN}$ order, scaling as $(v/c)^5$ relative to the Newtonian acceleration~\cite{Damour:1992tms}, whereas dipole radiation reaction enters at $1.5 \mathrm{PN}$ order and scales as $(v/c)^3$. Since $(v/c)^3\gg(v/c)^5$ in compact binaries, dipole radiation can become a dominant contribution to the orbital period derivative.
	To describe the resulting correction to the GR prediction for $\dot{P}_b$, we introduce a dimensionless parameter $B$ that characterizes the strength of dipole radiation in a model-independent manner~\cite{Alsing:2012,Will:2014cge}.
	
	In addition to dipole radiation, a time-varying gravitational constant $\dot{G}/G$ provides another possible signature of departures from GR~\cite{Zhang:2019css}. 
	This idea dates back to Dirac~\cite{Dirac:1937} based on his large-number hypothesis proposed that the gravitational constant may vary on cosmological timescales. 
	Such a variation later emerged as a prediction of alternative theories of gravity, including scalar--tensor theories and theories with extra dimensions. 
	In these theories, the cosmological evolution of additional gravitational degrees of freedom can induce a time dependence in the effective gravitational coupling. 
	The resulting variation, characterized by the fractional rate of change $\dot{G}/G$, affects the gravitational binding energies and orbital dynamics of compact binaries, thereby introducing an additional contribution to the orbital period derivative $\dot{P}_b$.
	Since both effects contribute to $\dot{P}_b$, precise measurements of this parameter can constrain the parameter space $(B,\dot{G}/G)$ and thereby provide stringent tests of gravity beyond GR.
	
	This paper analyzes the measured orbital period derivative values of 25 binary pulsar systems. Under the assumption that $\dot{G}/G=0$, we first constrain the dipole radiation parameter $B$ for each individual system. 
	No evidence of dipole radiation is found in the analysis. 
	The physical interpretation of these results requires distinguishing between massless and massive scalar mode scenarios. 
	Massless scalar mode typically introduce significant additional dipole radiation channels that do not exist in GR, so the above results rule out gravitational dipole radiation associated with massless scalar mode. 
	For massive scalar mode, the mass threshold mechanism may suppress this radiation channel under specific conditions, so no definitive conclusion can currently be drawn regarding the gravitational dipole radiation they produce. 
	If the non detections are attributed to this suppression, the scalar mode mass must satisfy $m_s\gtrsim6.1\times10^{-19}\,\mathrm{eV}$, with this threshold set by PSR~J1946$+$2052. 
	We then jointly constrain the parameter space $(B,\dot{G}/G)$ by combining measurements from pairs of binary pulsar systems with different orbital periods.
	Among the pairings considered, PSR~J1713$+$0747 and PSR~J1946$+$2052, provide the most stringent constraint on  parameter $B$ and $\dot{G}/G$.
	Both analyses yield results consistent with GR, with no statistically significant evidence for deviations.
	
	This paper is organized as follows. 
	In Section~\ref{DIPOLE}, we formulate an orbital period derivative model beyond GR that incorporates dipole radiation and a time-varying gravitational constant. 
	In Section~\ref{METHOD}, we select suitable binary pulsar systems and describe the method used to constrain the parameters using pulsar observational data. 
	In Section~\ref{sec:constraints}, we perform Monte Carlo analyses both with and without allowing the gravitational constant to vary and present the resulting constraints. Finally, Section~\ref{SUMMARY} summarizes our results and discusses their implications.
	
	\section{Dipole Radiation and Time-Varying Gravitational Constant }
	\label{DIPOLE}
	Dipole radiation is among the key predictions of many modified gravity theories. Its contribution to orbital period derivative, characterized by $\dot{P}_b^{\mathrm{D}}$, is parameterized as~\cite{Barausse:2016,Wex:2000seb}
\begin{equation}
	\begin{aligned}
		\dot{P}_b^{\mathrm{D}}
		&=
		\dot{P}_b^{\mathrm{GR}}\,B
		\left(\frac{P_b}{2\pi T_\odot m}\right)^{2/3}
		\\
		&\quad\times
		\frac{\left(1+\frac{e^2}{2}\right)(1-e^2)}
		{1+\frac{73}{24}e^2+\frac{37}{96}e^4}
		\Theta(\omega-m_s),
	\end{aligned}
	\label{eq:dipole}
\end{equation}
	where $T_\odot \equiv GM_\odot/c^3 \simeq 4.9255\,\mu\mathrm{s}$ is the solar mass time, and $m = m_p + m_c$ is the total mass of the binary in units of $M_\odot$. $P_b$ is the orbital period and $e$ is the eccentricity. 
	$\dot{P}_b^{\mathrm{GR}}$ is the orbital period derivative predicted by GR due to quadrupolar gravitational radiation. 
	The dimensionless parameter $B$ provides a model-independent parametrization of the dipole contribution to the orbital period derivative.
	In the specific gravity model, dipole radiation parameter $B$ is related to the theoretical model parameters,  constraints on dipole radiation parameter $B$ \cite{Wang:2026cdr} can be translated into constraints on the theoretical model parameters.
	$\omega$ is the orbital angular frequency, and $m_s$ is the mass of the scalar mode that propagates dipole radiation. 
	The Heaviside function $\Theta(\omega-m_s)$ imposes the kinematic condition $\omega>m_s$, (we adopt natural units $\hbar=c=1$). 
	Compared with the parametrizations in Refs.~\cite{Seymour:2020,Zhu:2015ttg}, the present expression explicitly includes the orbital eccentricity $e$ and the scalar mode mass.
	
	A time-varying gravitational constant, characterized by $\dot{G}/G$, introduces an additional contribution $\dot{P}_b^{\dot G}$ \cite{Nordtvedt:1990ggc}.
	\begin{equation}
		\dot{P}_b^{\dot G}
		\simeq
		-2\frac{\dot{G}}{G}
		\left[
		1
		- \frac{2m_p+3m_c}{2m}s_p
		- \frac{2m_c+3m_p}{2m}s_c
		\right]P_b,
		\label{eq:Gvary}
	\end{equation}
	where $s_p$ and $s_c$ denote the gravitational sensitivities of the pulsar and its companion. 
	For weakly self-gravitating objects such as white dwarfs, the gravitational sensitivity can be approximated by $s_c \simeq -E_{c,\mathrm{grav}}/(m_c c^2)$, where $E_{c,\mathrm{grav}}$ is the gravitational binding energy of the companion. 
	Typical white dwarf sensitivities range from $10^{-5}$ to $10^{-4}$~\cite{Freire:2012rpd}, which are orders of magnitude smaller than those of neutron stars. 
	In particular, the sensitivity of a neutron star with a mass of $1.33\,M_\odot$ is typically estimated to be $s_p \simeq 0.16$~\cite{Zhu:2019}. 
	Assuming to first order that the sensitivity scales linearly with the neutron star mass, we therefore adopt $s_p = 0.16(m_p/1.33\,M_\odot)$~\cite{Lattimer:2001} throughout our analysis. 
	The contribution of a time-varying $G$ to the orbital period derivative simplifies under the sensitivity approximations appropriate to each binary type. For the neutron star (NS)–white dwarf (WD) binaries, the white dwarf sensitivity is negligible ($s_c \simeq 0$), whereas for NS--NS binaries with similar component masses and compactness, one may adopt $s_c \simeq s_p$.
	Under these approximations, Eq.~(\ref{eq:Gvary}) takes the following forms for NS--WD and NS--NS binaries, respectively
	\begin{align}
		\dot{P}_{b}^{G}
		&\simeq
		-2\frac{\dot{G}}{G}
		\left[
		1-\left(1+\frac{3m_c}{2m}\right)s_p
		\right]P_b ,
		\label{eq:GNSWD}
		\\
		\dot{P}_{b}^{G}
		&\simeq
		-\frac{\dot{G}}{G}(2-5s_p)P_b .
		\label{eq:GNSNS}
	\end{align}
	
	Combining the contributions from dipole radiation and a time-varying gravitational constant, parameterized by $B$ and $\dot{G}/G$, we write the intrinsic orbital period derivative as
	\begin{align}
		\dot{P}_b^{\mathrm{int}}
		&=
		\dot{P}_b^{\mathrm{GR}}
		+\dot{P}_b^{\mathrm{D}}
		+\dot{P}_b^{\mathrm{G}}.
		\label{eq:joint}
	\end{align}
	This expression provides the basis for jointly constraining parameter space $(B,\dot{G}/G)$ using binary pulsar observational data. 
	In the following section, we will describe the method to constrain the parameter from binary pulsars observational data. 
	\section{Method}
	\label{METHOD} 
	Binary pulsar timing provides stringent tests of gravitational theories. 
	The observed orbital period derivative $\dot{P}_b^{\mathrm{obs}}$ can be decomposed into several physical contributions~\cite{Lazaridis:2009gdt}
	\begin{equation}
		\dot{P}_b^{\mathrm{obs}} = \dot{P}_b^{\mathrm{m}} + \dot{P}_b^{\mathrm{T}} + \dot{P}_b^{\mathrm{int}} + \dot{P}_b^{\mathrm{Gal}} + \dot{P}_b^{\mathrm{Shk}},
		\label{eq:obs}
	\end{equation}
	where $\dot{P}_b^{\dot{m}}$ and $\dot{P}_b^{\mathrm{T}}$ denote the contributions from stellar mass loss and tidal interactions, respectively. 
	The terms $\dot{P}_b^{\mathrm{Gal}}$ and $\dot{P}_b^{\mathrm{Shk}}$ represent the Galactic acceleration and Shklovskii corrections, respectively~\cite{Pathak:2019cms}. 
	The Shklovskii effect arises from the transverse proper motion of the pulsar and produces an apparent acceleration, whereas the Galactic correction results from the relative acceleration between the binary system and the Solar System in the Galactic potential. 
	For the binary pulsars considered here, stellar mass loss and tidal interactions contribute negligibly at the current measurement precision. We therefore obtain the intrinsic orbital period derivative as 
	\begin{equation}
		\dot{P}_b^{\mathrm{int}}
		=
		\dot{P}_b^{\mathrm{obs}}
		- \dot{P}_b^{\mathrm{Shk}}
		- \dot{P}_b^{\mathrm{Gal}}.
		\label{eq:intrinsic2}
	\end{equation}
	
	To compare the intrinsic orbital period derivatives obtained from Eq.~\eqref{eq:intrinsic2} with the GR predictions, we select 25 binary pulsar systems that satisfy the following two criteria: (i) the intrinsic orbital period derivative $\dot{P}_b^{\mathrm{int}}$ can be reliably determined by correcting the observed value for the Shklovskii and Galactic acceleration contributions; and (ii) the component masses, $m_p$ and $m_c$, can be determined independently of $\dot{P}_b^{\mathrm{int}}$. The intrinsic orbital period derivatives and relevant pulsar parameters are summarized in Table~\ref{tab:kinematic}.
	Using these data, we perform two analyses.
	
	In the first analysis, we use the five observables $(\dot{\omega}, \gamma, r, \allowbreak
	s, \dot{P}_b)$ of the 25 selected binary pulsar systems to constrain the three unknown quantities $(m_p,m_c,B)$. 
	The parameters $\dot{\omega}$, $\gamma$, $r$, and $s$\footnote{Here, $\dot{\omega}$ is the periastron advance rate; $\gamma$ is the Einstein delay amplitude, combining gravitational redshift and time dilation; and $r$ and $s$ are the Shapiro delay range and shape parameters, respectively.} characterize the conservative orbital dynamics of the binary system and are expected to agree with the GR predictions under the adopted screening scenario.  
	We use the PK parameters to constrain the masses and parameter $B$ through a two-stage Monte Carlo analysis. 
	In the simulation, the observables are sampled from Gaussian distributions with means and standard deviations given by their fitted values and uncertainties, respectively.  We first construct the mass distributions of $m_p$ and $m_c$ by solving the relations for two measured PK parameters other than $\dot{P}_b$ in $10^5$ Monte Carlo simulations. 
	We then use these mass distributions of $m_p$ and $m_c$, together with the measured value and uncertainty of $\dot{P}_b^{\mathrm{int}}$, to infer the distribution of $B$ in $10^5$ Monte Carlo simulations, from which we derive the constraints on parameter $B$ at $68.3\%$ confidence level (CL) reported in Table~\ref{subsec:dipole}.
	
	In the second analysis, we constrain the parameter space $(B,\dot{G}/G)$ using multiple pairs of binary pulsar systems with different orbital periods. 
	For each pair, we apply Eq.~\eqref{eq:joint} to both systems and solve the resulting equations simultaneously in $10^5$ Monte Carlo simulations to construct the probability distributions of $B$ and $\dot{G}/G$.
	We use these distributions to derive the $68.3\%$ CL constraints on both parameters, together with the $95.4\%$ CL upper limit on $|B|$.
	\section{Binary pulsar Constraints}
	\label{sec:constraints}
	
	\subsection{Constraints on dipole radiation}
	\label{subsec:dipole}
	
	We first determine the maximum scalar mode mass that allows dipole radiation to propagate in each of the 25 binary pulsar systems.  
	This result need that the scalar mode is excited if and only if its frequency (energy) is greater than its mass.
	The resulting mass thresholds are summarized in Table~\ref{tab:dipole}. 
	For scalar mode masses below the corresponding thresholds, dipole radiation can provide an additional channel of orbital energy loss and thereby modify $\dot{P}_b$. We therefore use the intrinsic orbital period derivatives of the 25 systems to infer individual constraints on parameter $B$.
	The resulting constraints on parameter $B$ at $68.3\%$ CL and upper limits on $|B|$ at $95.4\%$ CL are summarized in Table~\ref{tab:dipole}, with the corresponding distributions displayed as violin plots in Fig.~\ref{fig:violinverticalspacing}.
	A comparison of these results shows that the upper limits on $|B|$ span nearly seven orders of magnitude, from $3.8\times10^{-9}$ for PSR~J0737$-$3039 to $2.2\times10^{-2}$ for PSR~J2045$+$3633, reflecting differences in timing precision and orbital configurations across the sample.
	Among these systems, PSR J0737$-$3039~\cite{Freire:2024gew}, the first known double pulsar system~\cite{Yang:2026}, yields the tightest bound on parameter $B$. 
	Its precisely measured intrinsic orbital period derivative agrees closely with the GR prediction, with $\dot{P}_b^{\mathrm{int}}/\dot{P}_b^{\mathrm{GR}}=0.999963(63)$.
	All systems show no statistically significant departure from GR.
	This rules out dipole radiation from scalar mode without mass.
	
	If the Compton angular frequency reaches or exceeds the orbital angular frequency, the orbital-fundamental dipole channel is closed. 
	This threshold is set by PSR~J1946$+$2052, which has the shortest orbital period in the sample, yielding the conditional mass requirement $m_s\gtrsim6.1\times10^{-19}\mathrm{eV}$.
	In this case, there is still no definite conclusion on the gravitational dipole radiation of massive scalar mode.
	
	\begin{landscape}
		\thispagestyle{empty}
		
		\begin{table}[t]
			\centering
			\large
			\renewcommand{\arraystretch}{1.6}
			\setlength{\tabcolsep}{8pt}
			
			\caption{Binary pulsar parameters: orbital period, eccentricity, intrinsic orbital period derivative rate, with pulsar and companion masses.}
			\label{tab:kinematic}
			
			\resizebox{0.995\linewidth}{!}{%
				\begin{tabular}{l c c c c c c c c}
					
					\toprule
					Pulsar & $P_b$ (days) & $e$ & $\dot{P}_b^{\mathrm{Obs}}$ (days) & $\dot{P}_b^{\mathrm{Shk}}$ (days) & $\dot{P}_b^{\mathrm{Gal}}$ (days) & $\dot{P}_b^{\mathrm{int}}$ (days) & $m_p$ ($M_\odot$) & $m_c$ ($M_\odot$) \\
					
					\hline
					J1614$-$2230~\cite{Wang:2022ptd} & 8.68661942171(9) & 0.000001333(8) & $1.7(2)\times10^{-12}$ & $1.3(1)\times10^{-12}$ & $2.6^{+0.7}_{-0.6}\times10^{-15}$ & $3.97(2.24)\times10^{-13}$ & 1.97(4) & 0.493(3) \\
					J1141$-$6545~\cite{Bhat:2008grl} & 0.1976509593(1) & 0.171884(2) & $-4.03(25)\times10^{-13}$ & $6.71(173)\times10^{-15}$ & $-5.05(44)\times10^{-15}$ & $-4.01(25)\times10^{-13}$ & 1.27(1) & 1.02(1) \\
					B2127$+$11C~\cite{Jacoby:2006mod} & 0.33528204828(5) & 0.681395(2) & $-3.96(5)\times10^{-12}$ & ... & ... & $-3.95(13)\times10^{-12}$ & 1.36(1) & 1.35(1) \\
					J1946$+$2052~\cite{Meng:2025dns} & 0.07848805554(2) & 0.0638363(8) & $1.8288(16)\times10^{-12}$ & ... & ... & $-1.8288(16)\times10^{-12}$ & 1.284(2) & 1.248(2) \\
					J1738$+$0333~\cite{Freire:2012rpd} & 0.3547907398724(13) & $0.34(11)\times10^{-6}$ & $-17.0(31)\times10^{-15}$ & $-8.2^{+0.6}_{-0.5}\times10^{-15}$ & $-0.58^{+0.16}_{-0.14}\times10^{-15}$ & $-2.59(32)\times10^{-14}$ & 1.46(6) & 0.18(1) \\
					J0348$+$0432~\cite{Antoniadis:2013mpc} & 0.102424062722(7) & $0.24\times10^{-5}$ & $-0.273(45)\times10^{-12}$ & $-0.0129^{+0.0025}_{-0.0021}\times10^{-13}$ & $-0.0037^{+0.0006}_{-0.0005}\times10^{-13}$ & $-0.273(45)\times10^{-12}$ & 2.01(4) & 0.172(3) \\
					J1012$+$5307~\cite{Zhang:2019cgs} & 0.60467271355(3) & $1.2(3)\times10^{-6}$ & ... & ... & ... & $-1.5(15)\times10^{-14}$ & 1.64(22) & 0.16(2) \\
					J0751$+$1807~\cite{Desvignes:2016hpt} & 0.263144270792(7) & $3.3(5)\times10^{-6}$ & $-3.50(25)\times10^{-14}$ & -- & -- & $-4.7(4)\times10^{-14}$ & 1.64(15) & 0.16(1) \\
					J1227$-$6208~\cite{ColomiBernadich:2024psr} & 6.7210192(3) & 0.00114918(4) & ... & ... & ... & $3.70(250)\times10^{-13}$ & 1.53(10) & 1.39(5) \\
					J2222$-$0137~\cite{Guo:2021psr} & 2.445759995469(5) & 0.00038092(1) & $0.2586(69)\times10^{-12}$ & ... & ... & $-0.5(7)\times10^{-14}$ & 1.82(1) & 1.31(1) \\
					J1713$+$0747~\cite{Zhu:2015ttg} & 67.82513682426(16) & 0.000074940(1) & $0.36(17)\times10^{-12}$ & $0.65(2)\times10^{-12}$ & $-0.10(2)\times10^{-12}$ & $-0.20(17)\times10^{-12}$ & 1.3(2) & 0.28(3) \\
					J1909$-$3744~\cite{Liu:2020rps} & 1.533449474305(5) & $1.15(7)\times10^{-7}$ & $5.1087(13)\times10^{-13}$ & $5.13(8)\times10^{-13}$ & $-0.0265(6)\times10^{-13}$ & $-4.78(800)\times10^{-15}$ & 1.49(1) & 0.209(1) \\
					J1949$+$3106~\cite{Zhu:2019mmb} & 1.9495374(6) & 0.000043124(36) & $-0.046(28)\times10^{-12}$ & ... & ... & $-4.52(568)\times10^{-14}$ & 1.3(2) & 0.8(1) \\
					J2045$+$3633~\cite{McKee:2020pmm} & 32.29784447(8) & 0.017212447(6) & $3.60(53)\times10^{-12}$ & $1.37(27)\times10^{-13}$ & $2.43(26)\times10^{-14}$ & $4.69(530)\times10^{-12}$ & 1.26(3) & 0.88(1) \\
					J1933$-$6211~\cite{Geyer:2023mmg} & 12.819406716(1) & $1.26(2)\times10^{-6}$ & $7(1)\times10^{-13}$ & $5^{+2}_{-1}\times10^{-13}$ & $0.3^{+0.2}_{-0.1}\times10^{-13}$ & $-2(3)\times10^{-13}$ & 1.4(3) & 0.43(5) \\
					J1528$-$3146~\cite{Berthereau:2023rtc} & 3.1803502(2) & 0.0002137(2) & $-0.7(22)\times10^{-14}$ & ... & ... & $-1.24(220)\times10^{-14}$ & 1.6(1) & 1.3(1) \\
					J0437$-$4715~\cite{Reardon:2024nsm} & 5.741046(3) & $1.91811(15)\times10^{-5}$ & $3.7329(15)\times10^{-12}$ & ... & ... & $-0.70(838)\times10^{-15}$ & 1.446(45) & 0.224(4) \\
					J0509$+$3801~\cite{McEwen:2024gbn} & 0.37958378732(9) & 0.586409(3) & ... & ... & ... & $-1.37(7)\times10^{-12}$ & 1.412(6) & 1.399(6) \\
					J1906$+$0746~\cite{Vleeschower:2026ltt} & 0.16599304521(4) & 0.0853022(4) & $-5.65(2)\times10^{-13}$ & ... & ... & $0.70(30)\times10^{-12}$ & 1.316(5) & 1.297(5) \\
					J1757$-$1854~\cite{Cameron:2018htr} & 0.18353783587(5) & 0.6058142(10) & ... & ... & ... & $-5.3(2)\times10^{-12}$ & 1.392(3) & 1.341(3) \\
					B1913$+$16~\cite{Weisberg:2010tmb} & 0.322997448911(4) & 0.6171340(4) & $-2.423(1)\times10^{-12}$ & ... & $-0.027(5)\times10^{-12}$ & $-2.398(4)\times10^{-12}$ & 1.438(1) & 1.390(1) \\
					J1756$-$2251~\cite{Ferdman:2014psr} & 0.31963390143(3) & 0.1805694(2) & $-2.29(5)\times10^{-13}$ & ... & ... & $-0.234(9)\times10^{-12}$ & 1.341(7) & 1.230(7) \\
					B1534$+$12~\cite{Fonseca:2014csg} & 0.420737298879(2) & 0.27367752(7) & $-0.1366(3)\times10^{-13}$ & ... & ... & $-1.880(38)\times10^{-13}$ & 1.3330(2) & 1.3455(2) \\
					J0737$-$3039~\cite{Freire:2024gew} & 0.10225156248(5) & 0.0877775(9) & ... & ... & ... & $-1.247752(79)\times10^{-12}$ & 1.3381(7) & 1.2489(7) \\
					J1856$-$0039~\cite{Yang:2026} & 0.09851259274(5) & 0.106322(11) & $-1.284 (19)\times10^{-12}$ & ... & ... & $-1.284 (19)\times10^{-12}$ & 1.304(22) & 1.185(22) \\
					\midrule
					\bottomrule
				\end{tabular}%
			}
			
			\par\smallskip
			\begin{minipage}{0.995\linewidth}
				\footnotesize
				\raggedright
				\textit{Notes.}
				$P_b$ is the orbital period.
				$e$ is the orbital eccentricity.
				$\dot{P}_b^{\mathrm{Obs}}$ is the observed orbital period derivative.
				$\dot{P}_b^{\mathrm{Shk}}$ is the contribution from the Shklovskii
				effect due to the transverse motion of the binary.
				$\dot{P}_b^{\mathrm{Gal}}$ is the contribution from the differential
				Galactic acceleration between the binary and the Solar System.
				$\dot{P}_b^{\mathrm{int}}$ is the intrinsic orbital period derivative.
				$m_p$ is the pulsar mass.
				$m_c$ is the companion mass.
			\end{minipage}
		\end{table}
	\end{landscape}
	\clearpage
	
	\begin{landscape}
		\thispagestyle{empty}
		\begin{figure}[p]
			\centering
			\includegraphics[width=0.95\linewidth]{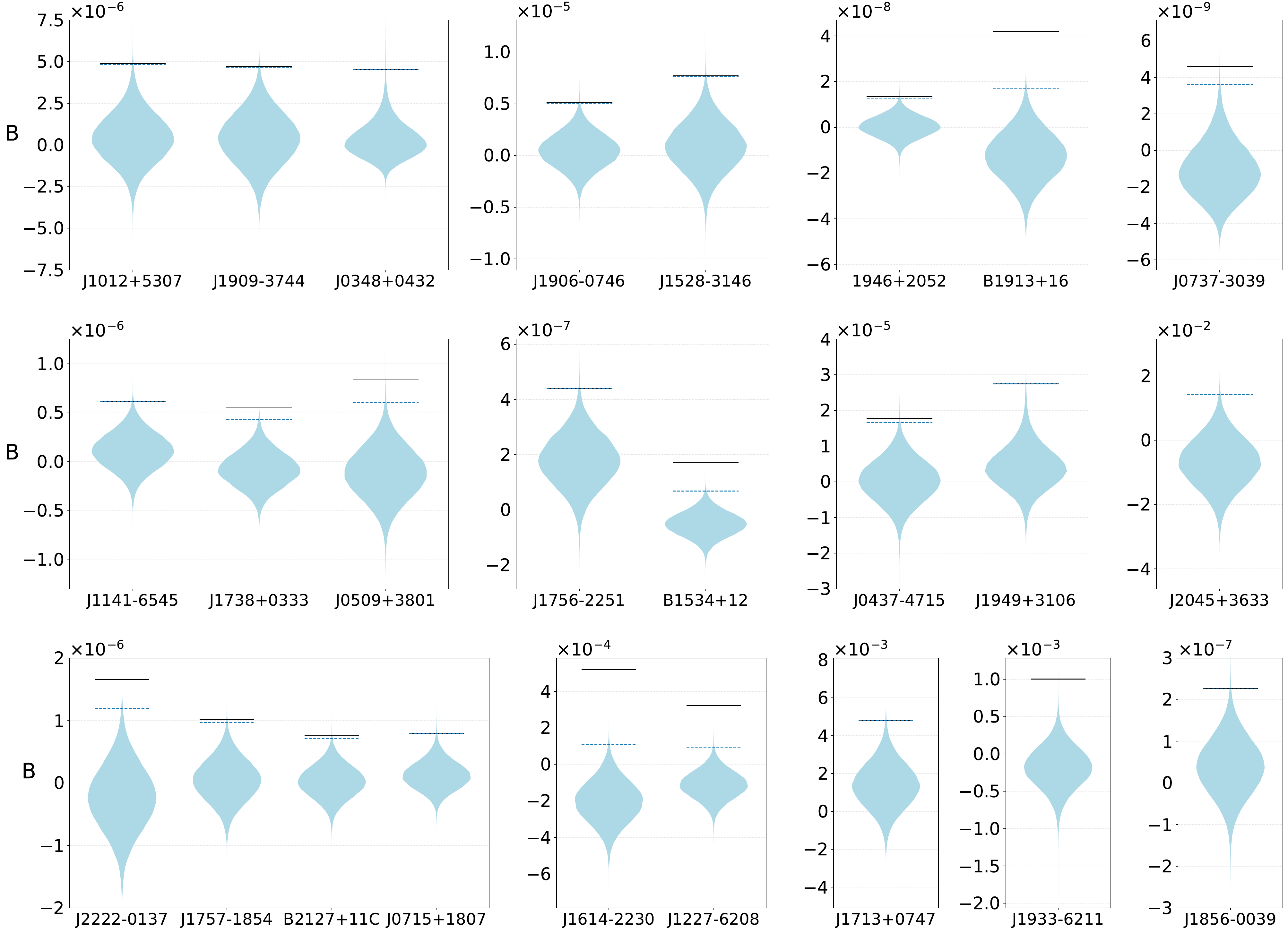}
			\caption{Violin plots of the parameter $B$ for binary pulsars.
				The blue and black lines mark the upper bounds on $B$ and
				$\lvert B\rvert$, at the $95.4\%$ CL.}
			\label{fig:violinverticalspacing}
		\end{figure}
	\end{landscape}
	
	\clearpage
	
	\begin{table*}[!t]
		\centering
		\caption{Constraints on dipole radiation and scalar mode mass
			thresholds for the 25 binary pulsar systems.}
		\label{tab:dipole}
		
		\small
		\renewcommand{\arraystretch}{1.15}
		\setlength{\tabcolsep}{4pt}
		
		\begin{tabularx}{0.75\textwidth}
			{@{}*{4}{>{\centering\arraybackslash}X}@{}}
			\toprule
			Pulsar
			& \shortstack{$B$\\(68.3\% CL)}
			& \shortstack{$|B|<$\\(95.4\% CL)}
			& \shortstack{$m_s$ (eV) $<$\\(95.4\% CL)}
			\\
			\midrule
			J1614$-$2230
			& $\phantom{-}2.0^{+1.0}_{-1.0}\times10^{-4}$
			& $4.3\times10^{-4}$ & $5.5\times10^{-21}$ \\
			
			J1141$-$6545
			& $\phantom{-}1.1^{+1.9}_{-1.9}\times10^{-7}$
			& $4.8\times10^{-7}$ & $2.4\times10^{-19}$ \\
			
			B2127$+$11C
			& $\phantom{-}0.2^{+2.5}_{-2.5}\times10^{-7}$
			& $5.8\times10^{-7}$ & $1.4\times10^{-19}$ \\
			
			J1946$+$2052
			& $\phantom{-}0.2^{+4.6}_{-4.6}\times10^{-9}$
			& $1.0\times10^{-8}$ & $6.1\times10^{-19}$ \\
			
			J0348$+$0432
			& $\phantom{-}0.2^{+1.1}_{-0.9}\times10^{-6}$
			& $2.8\times10^{-6}$ & $4.7\times10^{-19}$ \\
			
			J1012$+$5307
			& $\phantom{-}0.4^{+1.5}_{-1.4}\times10^{-6}$
			& $3.6\times10^{-6}$ & $7.9\times10^{-20}$ \\
			
			J0751$+$1807
			& $\phantom{-}1.2^{+2.3}_{-2.2}\times10^{-7}$
			& $5.9\times10^{-7}$ & $1.8\times10^{-19}$ \\
			
			J1713$+$0747
			& $\phantom{-}1.4^{+1.0}_{-1.0}\times10^{-3}$
			& $3.8\times10^{-3}$ & $7.1\times10^{-22}$ \\
			
			J1909$-$3744
			& $\phantom{-}0.4^{+1.6}_{-1.6}\times10^{-6}$
			& $3.6\times10^{-6}$ & $3.1\times10^{-20}$ \\
			
			J1949$+$3106
			& $\phantom{-}3.8^{+6.0}_{-5.5}\times10^{-6}$
			& $1.8\times10^{-5}$ & $2.5\times10^{-20}$ \\
			
			J1528$-$3146
			& $\phantom{-}0.9^{+2.4}_{-2.4}\times10^{-6}$
			& $5.9\times10^{-6}$ & $1.5\times10^{-20}$ \\
			
			J0437$-$4715
			& $\phantom{-}0.3^{+5.8}_{-6.0}\times10^{-6}$
			& $1.4\times10^{-5}$ & $8.3\times10^{-21}$ \\
			
			J1906$+$0746
			& $\phantom{-}0.5^{+1.7}_{-1.7}\times10^{-6}$
			& $3.9\times10^{-6}$ & $2.9\times10^{-19}$ \\
			
			J1757$-$1854
			& $\phantom{-}0.4^{+3.6}_{-3.5}\times10^{-7}$
			& $7.7\times10^{-7}$ & $2.6\times10^{-19}$ \\
			
			J1756$-$2251
			& $\phantom{-}1.8^{+0.9}_{-0.9}\times10^{-7}$
			& $3.7\times10^{-7}$ & $1.5\times10^{-19}$ \\
			
			J0737$-$3039
			& $\phantom{-}1.2^{+1.6}_{-1.4}\times10^{-9}$
			& $3.8\times10^{-9}$ & $4.7\times10^{-19}$ \\
			
			J1856$-$0039
			& $\phantom{-}3.9^{+6.8}_{-6.8}\times10^{-8}$
			& $1.8\times10^{-7}$ & $4.9\times10^{-19}$ \\
			
			J1738$+$0333
			& $-0.8^{+1.8}_{-1.8}\times10^{-7}$
			& $4.3\times10^{-7}$ & $1.3\times10^{-19}$ \\
			
			J1227$-$6208
			& $-1.1^{+0.8}_{-0.8}\times10^{-4}$
			& $2.6\times10^{-4}$ & $7.1\times10^{-21}$ \\
			
			J2222$-$0137
			& $-2.3^{+5.2}_{-5.1}\times10^{-7}$
			& $1.3\times10^{-6}$ & $2.0\times10^{-20}$ \\
			
			J2045$+$3633
			& $-6.8^{+7.7}_{-7.7}\times10^{-3}$
			& $2.2\times10^{-2}$ & $1.5\times10^{-21}$ \\
			
			J1933$-$6211
			& $-1.8^{+2.7}_{-2.7}\times10^{-4}$
			& $7.5\times10^{-4}$ & $3.7\times10^{-21}$ \\
			
			J0509$+$3801
			& $-1.1^{+2.6}_{-2.6}\times10^{-7}$
			& $6.4\times10^{-7}$ & $1.3\times10^{-19}$ \\
			
			B1913$+$16
			& $-1.2^{+1.1}_{-1.1}\times10^{-8}$
			& $3.4\times10^{-8}$ & $1.5\times10^{-19}$ \\
			
			B1534$+$12
			& $-5.1^{+4.3}_{-4.3}\times10^{-8}$
			& $1.4\times10^{-7}$ & $1.1\times10^{-19}$ \\
			\bottomrule
		\end{tabularx}
	\end{table*}

	\subsection{Joint constraints on dipole radiation and time-varying
		gravitational constant}
	\label{subsec:joint}
	
	In this section, we consider the effects of both dipole radiation and a
	time-varying gravitational constant on the orbital period derivative and use pulsar observational data to constrain the parameter space $(B,\dot{G}/G)$.
	
\begin{figure*}[!t]
		\centering
		\includegraphics[width=0.7\textwidth]{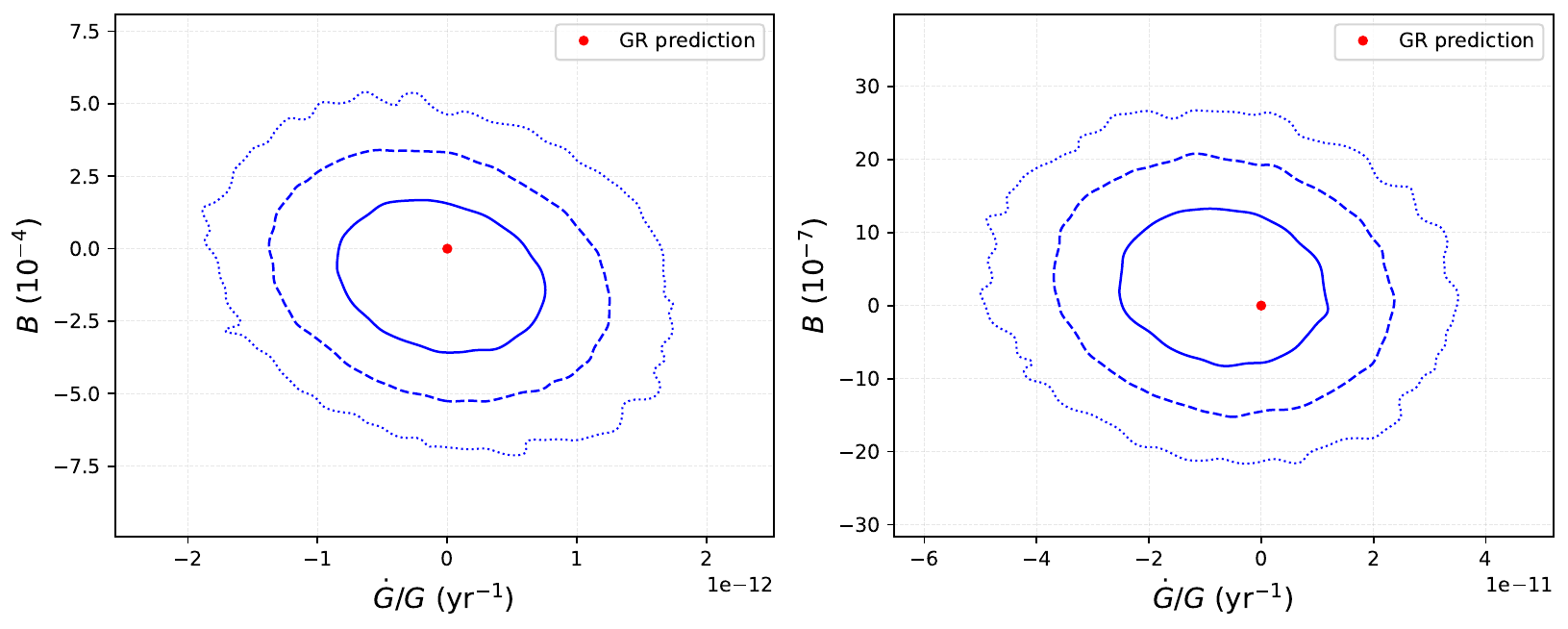}
		\caption{Confidence contours for the dipole radiation parameter
			$B$ and $\dot{G}/G$ obtained from joint analyses of
			PSR~J0437$-$4715 with PSR~J1713$+$0747 (upper panel) and
			PSR~J0348$+$0432 (lower panel), respectively.
			The innermost, intermediate, and outermost contours correspond
			to the $68.3\%$, $95.4\%$, and $99.7\%$ CL, respectively.
			The red point denotes the GR prediction,
			$B=0$ and $\dot{G}/G=0$.}
		\label{fig1}
	\end{figure*}

	We first analyze NS--WD binaries by combining observational data of PSR~J0437$-$4715~\cite{Verbiest:2008ptp} separately with  PSR~J1713$+$0747~\cite{Zhu:2019} and PSR~J0348$+$0432 to obtain joint constraints on the parameter space $(B,\dot{G}/G)$~\cite{Bussieres:2025ucm}. For the pulsars PSR~J0437$-$4715 and PSR J1713$+$0747, the constraints together with the $95.4\%$ CL upper limit on $|B|$ are
	\begin{equation*}
		\begin{aligned}
			\frac{\dot{G}}{G} &= (-0.5\pm5.2)\times10^{-13}\,\mathrm{yr}^{-1},
			&& \text{(68.3\% CL)} \\
			B &= (-1.0\pm1.7)\times10^{-4},
			&& \text{(68.3\% CL)} \\
			|B| &\leq 4.4\times10^{-4},
			&& \text{(95.4\% CL)}
		\end{aligned}
	\end{equation*}
	Similarly, a joint analysis of observational data from PSR J0437$-$4715 and PSR~J0348$+$0432 yields the following constraints 
	\begin{equation*}
		\begin{aligned}
			\frac{\dot{G}}{G} &= (-0.7\pm1.2)\times10^{-11}\,\mathrm{yr}^{-1},
			&& \text{(68.3\% CL)} \\
			B &= (2.6\pm7.0)\times10^{-7},
			&& \text{(68.3\% CL)} \\
			|B| &\leq 1.70\times10^{-6},
			&& \text{(95.4\% CL)}
		\end{aligned}
	\end{equation*}
	The joint constraints from the two NS--WD pairings are shown in Fig.~\ref{fig1}.
	Among these combinations, the pair consisting of PSR~J0437$-$4715 and PSR~J1713$+$0747 provides a stringent constraint on $\dot{G}/G$. 
	This outcome is attributed to the high timing precision of both systems, as well as the long orbital period of PSR~J1713$+$0747~\cite{Zhu:2015ttg}. 
	Its long orbital period enhances sensitivity to variations in the gravitational constant while simultaneously suppressing the contribution of dipole radiation.
	
\begin{figure*}[!t]
	\centering
	\includegraphics[width=0.7\textwidth]{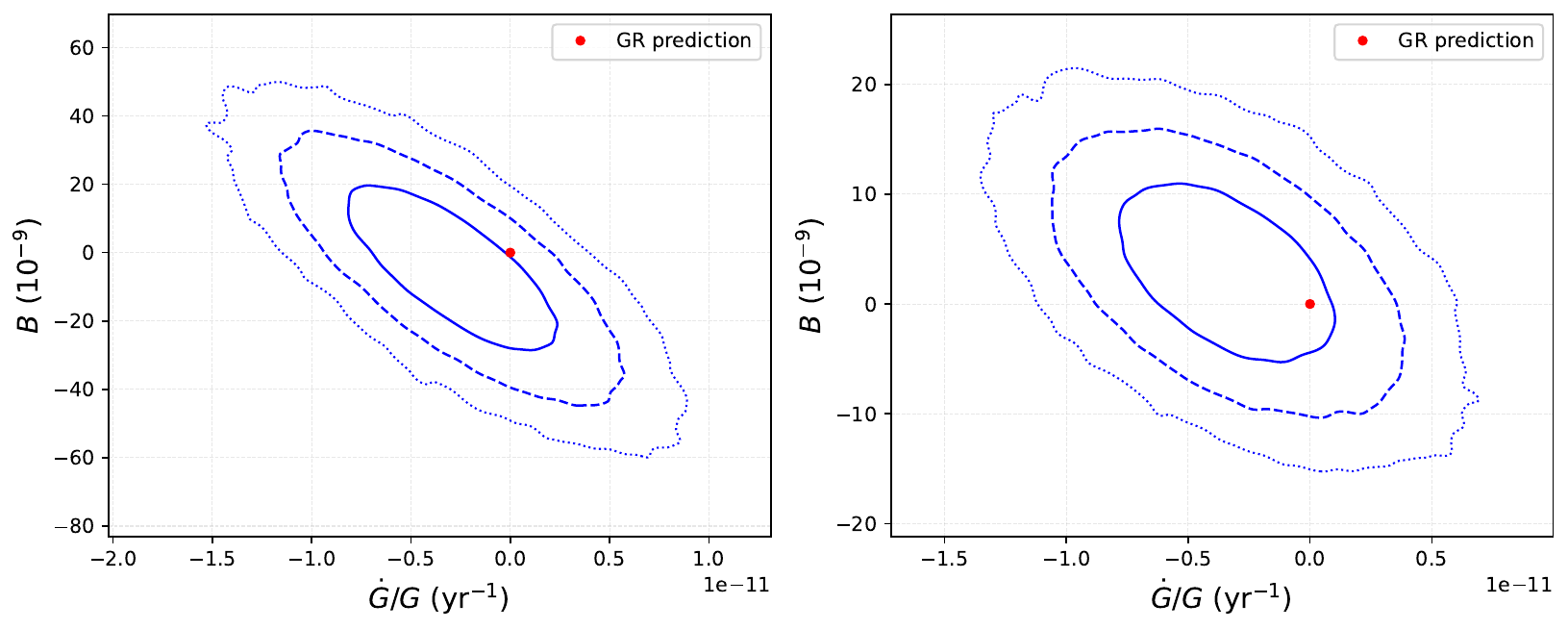}
	\caption{Confidence contours for the dipole radiation parameter
		$B$ and $\dot{G}/G$ obtained from joint analyses of
		PSR~B1534$+$12 with PSR~B1913$+$16 (upper panel) and
		PSR~J1946$+$2052 (lower panel), respectively.
		The innermost, intermediate, and outermost contours correspond
		to the $68.3\%$, $95.4\%$, and $99.7\%$ CL, respectively.
		The red point denotes the GR prediction,
		$B=0$ and $\dot{G}/G=0$.}
	\label{fig2}
\end{figure*}

	\begin{figure*}[!t]
	\centering
	\includegraphics[width=0.7\textwidth]{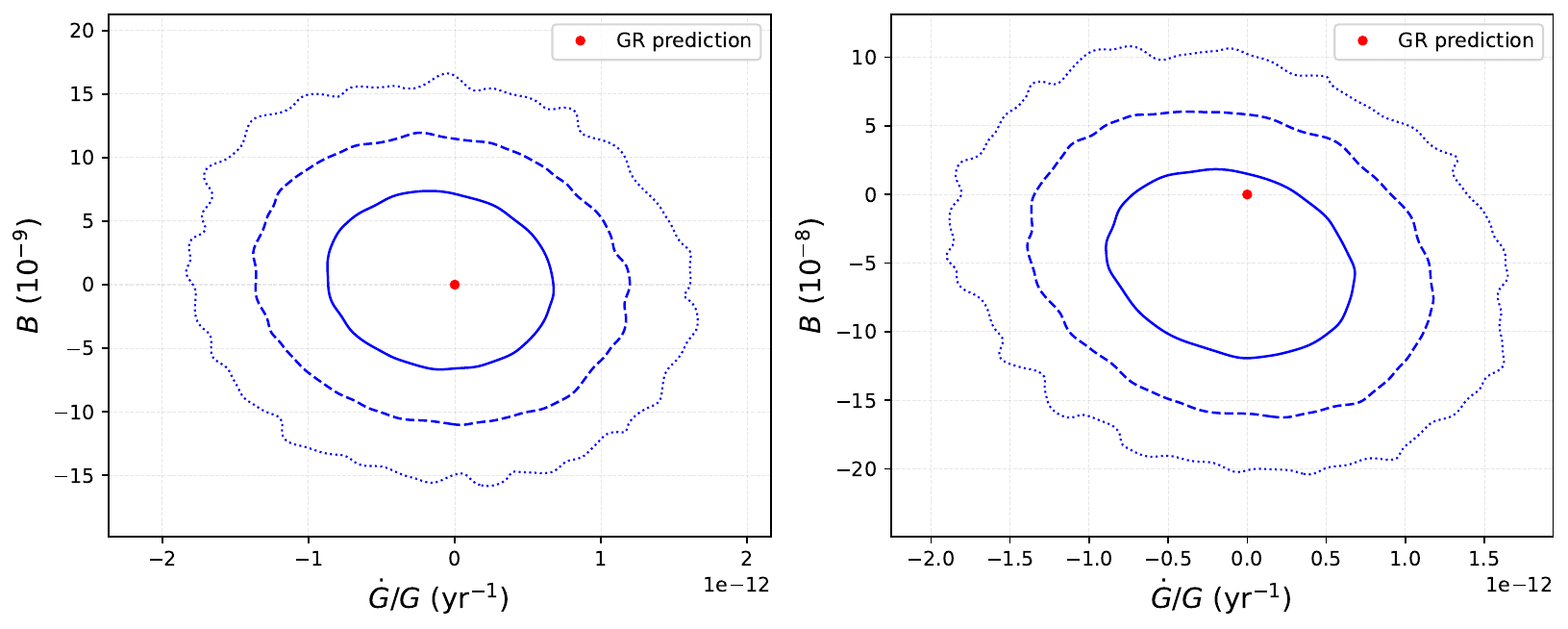}
	\caption{Confidence contours for the dipole radiation parameter
		$B$ and $\dot{G}/G$ obtained from joint analyses of
		PSR~J1713$+$0747 with PSR~J1946$+$2052 (upper panel) and
		PSR~B1534$+$12 (lower panel), respectively.
		The innermost, intermediate, and outermost contours correspond
		to the $68.3\%$, $95.4\%$, and $99.7\%$ CL, respectively.
		The red point denotes the GR prediction,
		$B=0$ and $\dot{G}/G=0$.}
	\label{fig3}
\end{figure*}
	
	For NS--NS binaries, we derive joint constraints by combining the observational data from PSR B1534$+$12~\cite{Fonseca:2014csg} separately with PSR B1913$+$16~\cite{Weisberg:2010tmb} and PSR J1946$+$2052\allowbreak~\cite{Meng:2025dns}.
	By jointly analyzing the observational data for PSR \allowbreak B1534$+$12 and PSR B1913$+$16, we obtain the following constraints
	\begin{equation*}
		\begin{aligned}
			\frac{\dot{G}}{G} &= (-2.9\pm3.4)\times10^{-12}\,\mathrm{yr}^{-1},
			&& \text{(68.3\% CL)} \\
			B &= (-0.5\pm1.6)\times10^{-8},
			&& \text{(68.3\% CL)} \\
			|B| &\leq 3.7\times10^{-8}.
			&& \text{(95.4\% CL)}
		\end{aligned}
	\end{equation*}   
	Similarly, based on the combined timing data analysis of PSR~B1534$+$12 and PSR~J1946$+$2052, we obtain the following constraints
	\begin{equation*}
		\begin{aligned}
			\frac{\dot{G}}{G} &= (-3.4\pm2.9)\times10^{-12}\,\mathrm{yr}^{-1},
			&& \text{(68.3\% CL)} \\
			B &= (2.9\pm5.3)\times10^{-9},
			&& \text{(68.3\% CL)} \\
			|B| &\leq 1.3\times10^{-8}.
			&& \text{(95.4\% CL)}
		\end{aligned}
	\end{equation*}
	The joint constraints on $B$ and $\dot{G}/G$ from the two NS--NS pairings are shown in Fig.~\ref{fig2}. The combination of PSR B1534$+$12 and PSR~J1946$+$2052 yields the tighter constraint on parameter $B$, benefiting from the short orbital period of PSR~J1946$+$2052 and the precision of the orbital period derivative measurements. 
	The short period enhances the dipole contribution, while precise measurements restrict the additional orbital period derivative allowed beyond the GR prediction.

	Finally, we combine the NS--WD binary PSR~J1713$+$\allowbreak0747 separately with the NS--NS binaries PSR~J1946$+$2052 and PSR~B1534$+$12 to constrain on the parameter space $(B, \allowbreak \dot{G}/G)$.
	Combining the observational data for PSR~\allowbreak J1713$+$0747 and PSR~J1946$+$2052, we derive the following constraints
	\begin{equation*}
		\begin{aligned}
			\frac{\dot{G}}{G} &= (-1.1\pm5.1)\times10^{-13}\,\mathrm{yr}^{-1},
			&& \text{(68.3\% CL)} \\
			B &= (0.4\pm4.6)\times10^{-9},
			&& \text{(68.3\% CL)} \\
			|B| &\leq1.0\times10^{-8}.
			&& \text{(95.4\% CL)}
		\end{aligned}
	\end{equation*}
	Similarly, combining the observational data for PSR J1713\allowbreak$+$0747 and PSR~B1534$+$12,  we derive the following constraints
	\begin{equation*}
		\begin{aligned}
			\frac{\dot{G}}{G} &= (-1.0\pm5.1)\times10^{-13}\,\mathrm{yr}^{-1},
			&& \text{(68.3\% CL)} \\
			B &= (-5.0\pm4.5)\times10^{-8},
			&& \text{(68.3\% CL)} \\
			|B| &\leq 1.4\times10^{-7}.
			&& \text{(95.4\% CL)}
		\end{aligned}
	\end{equation*}
	The resulting joint constraints are shown in Fig.~\ref{fig3}. 
	Among the systems available for our analysis, PSR~J1713$+$0747 has the longest orbital period, whereas PSR~J1946$+$2052 has the shortest orbital period. 
	Their combination thus spans the largest orbital-period range in our sample, and provides the most stringent constraint on parameter $B$.
	The long orbit period of PSR~J1713$+$0747 enhances sensitivity to $\dot{G}/G$, while the compact orbit of PSR~J1946$+$2052 strengthens the response to dipole radiation. 
	These complementary sensitivities help reduce the degeneracy between $B$ and $\dot{G}/G$, enabling stringent joint constraints on both parameters.
	
	Joint analyses of binary pulsars with different orbital periods provide complementary constraints on the parameter space $(B,\dot{G}/G)$. This approach exploits the distinct orbital period dependences of the two effects to reduce their degeneracy.  
	All results remain consistent with GR, with no statistically significant evidence for either effect.
	
	\section{Summary}
	\label{SUMMARY}
	In this work, we use binary pulsar systems as precision laboratories to test GR by constraining the dipole radiation parameter $B$ and a time-varying gravitational constant, $\dot{G}/G$.
	Setting $\dot{G}/G=0$, we first derive constraints on the dipole radiation parameter $B$ from 25 binary pulsar systems.
	Among them, PSR~J0737$-$3039 provides the most stringent constraint, with $|B|<3.8\times10^{-9}$ at the 95.4\% CL. 
	The results of all tests show no statistically significant deviation from GR, and rules out the gravitational dipole radiation of the massless scalar mode.
	No definitive conclusion has yet been reached regarding the gravitational dipole radiation of massive scalar fields.  
	Dipole radiation in these pulsar binary systems is assumed to be suppressed by a mass threshold, a lower bound can be established for $m_s\gtrsim6.1\times10^{-19}\,\mathrm{eV}$.
	We then extend our analysis to jointly constrain the parameter space $(B,\dot{G}/G)$. 
	Among the considered combinations, PSR~J1713$+$0747 and PSR~J1946$+$2052, with their significant orbital period difference, provide the tightest joint constraint on parameter $B$, with $|B|\leq1.0\times10^{-8}$ at the $95.4\%$ CL. This combination also yields a stringent constraint on $\dot{G}/G$, with $\dot{G}/G=(-1.1\pm5.1)\times10^{-13}\,\mathrm{yr}^{-1}$ at the $68.3\%$ CL. 
	Both analyses reveal no statistically significant evidence for deviations from GR. 
	
	\section*{Acknowledgements}
	
	This work is supported by the National Natural Science
	Foundation of China (NSFC) under Grant Nos.~12575065 and 11903033,
	and the Fundamental Research Funds for the Central Universities
	under Grant No.~WK2030000036.

\end{document}